\documentclass{vgtc}                          

\graphicspath{{figures/}{pictures/}{images/}{./}} 

\usepackage{times}                     

\usepackage{tabu}                      
\usepackage{booktabs}                  
\usepackage{lipsum}                    
\usepackage{mwe}                       

\usepackage{mathptmx}                  

\usepackage{subcaption}  
\usepackage{graphicx} 
\usepackage{float}
\usepackage{placeins}
\usepackage{booktabs}
\usepackage{multirow}
\usepackage{tikz}
\usepackage{longtable}
\usetikzlibrary{calc}

\usepackage{xcolor}
\usepackage{tikz}
\usepackage{adjustbox}

\usepackage{wasysym}                   

\definecolor{GoalBlue}{HTML}{4AA4BB}
\definecolor{GoalPending}{HTML}{D9DEE5}
\definecolor{TeaserAccent}{RGB}{78,111,124}

\newcommand{\GoalTag}[1]{%
  \tikz[baseline=(goal.base)]{
    \node[
      fill=GoalBlue,
      text=white,
      rounded corners=1.2pt,
      inner xsep=2pt,
      inner ysep=0.4pt,
      text height=1.45ex,
      text depth=0.25ex,
      font=\bfseries\scriptsize
    ] (goal) {G#1};
  }%
}

\definecolor{ProgressFill}{HTML}{3F3F3F}
\definecolor{ProgressBorder}{HTML}{6A6A6A}

\newcommand{\ProgressBar}[2]{%
  \begingroup
  \setlength{\fboxsep}{0pt}%
  \raisebox{0.05ex}[1.15ex][0.15ex]{%
    \begin{tikzpicture}[x=1em,y=1em]
      \def\barw{1.6}
      \def\barh{0.48}
      \pgfmathsetmacro{\fillw}{#1/#2*\barw}
      \draw[ProgressBorder, line width=0.3pt, fill=white]
        (0,0) rectangle (\barw,\barh);
      \fill[ProgressFill]
        (0,0) rectangle (\fillw,\barh);
    \end{tikzpicture}%
  }%
  \,#1/#2%
  \endgroup
}

\definecolor{g3}{HTML}{E2E6E6} 
\definecolor{g4}{HTML}{90D408} 
\definecolor{g5}{HTML}{005701} 

\newcommand{\SingleStackedBar}[5]{%
  \begingroup
  \setlength{\fboxsep}{0pt}%
  \begin{tikzpicture}[
    x=1em,
    y=1em,
    baseline={
      ([yshift=-0.5ex]current bounding box.center)
    }
  ]
    \def\barw{#1}
    \def\barh{0.55}

    \pgfmathsetmacro{\wThree}{#3/#2*\barw}
    \pgfmathsetmacro{\wFour}{#4/#2*\barw}
    \pgfmathsetmacro{\wFive}{#5/#2*\barw}

    \draw[
      fill=g3,
      draw=black!35,
      line width=0.15pt
    ]
      (0,0)
      rectangle
      (\wThree,\barh);

    \draw[
      fill=g4,
      draw=black!35,
      line width=0.15pt
    ]
      (\wThree,0)
      rectangle
      (\wThree+\wFour,\barh);

    \draw[
      fill=g5,
      draw=black!35,
      line width=0.15pt
    ]
      (\wThree+\wFour,0)
      rectangle
      (\barw,\barh);

    \ifdim\wThree pt>0.2pt
      \node[
        font=\tiny\bfseries,
        text=black,
        anchor=center,
        inner sep=0pt
      ] at
      (0.5*\wThree,0.5*\barh) {3};
    \fi

    \ifdim\wFour pt>0.2pt
      \node[
        font=\tiny\bfseries,
        text=black,
        anchor=center,
        inner sep=0pt
      ] at
      (\wThree+0.5*\wFour,0.5*\barh) {4};
    \fi

    \ifdim\wFive pt>0.2pt
      \node[
        font=\tiny\bfseries,
        text=white,
        anchor=center,
        inner sep=0pt
      ] at
({0.5*(\wThree+\wFour+\barw)},
 {0.5*\barh}) {5};
    \fi

    \draw[
      draw=black!35,
      line width=0.2pt
    ]
      (0,0)
      rectangle
      (\barw,\barh);

  \end{tikzpicture}%
  \endgroup
}

\newcommand{\VerticalTwoBars}[4]{%
  \begingroup
  \begin{tikzpicture}[
    x=1em,
    y=1em,
    baseline={
      ([yshift=-0.5ex]current bounding box.center)
    }
  ]
    \def\barw{#1}
    \def\barh{0.55}

    \def\bargap{0.2}

    \def\DrawStack##1##2##3##4{%
      \pgfmathsetmacro{\wThree}{##2/#2*\barw}
      \pgfmathsetmacro{\wFour}{##3/#2*\barw}
      \pgfmathsetmacro{\wFive}{##4/#2*\barw}

      \draw[
        fill=g3,
        draw=black!35,
        line width=0.15pt
      ]
        (0,##1)
        rectangle
        (\wThree,##1+\barh);

      \draw[
        fill=g4,
        draw=black!35,
        line width=0.15pt
      ]
        (\wThree,##1)
        rectangle
        (\wThree+\wFour,##1+\barh);

      \draw[
        fill=g5,
        draw=black!35,
        line width=0.15pt
      ]
        (\wThree+\wFour,##1)
        rectangle
        (\barw,##1+\barh);

      \ifdim\wThree pt>0.2pt
        \node[
          font=\tiny\bfseries,
          text=black,
          anchor=center,
          inner sep=0pt
        ] at
        (0.5*\wThree,##1+0.5*\barh) {3};
      \fi

      \ifdim\wFour pt>0.2pt
        \node[
          font=\tiny\bfseries,
          text=black,
          anchor=center,
          inner sep=0pt
        ] at
        (\wThree+0.5*\wFour,##1+0.5*\barh) {4};
      \fi

        \ifdim\wFive pt>0.2pt
          \node[
            font=\tiny\bfseries,
            text=white,
            anchor=center,
            inner sep=0pt
          ] at
          ({0.5*(\wThree+\wFour+\barw)},
           {##1+0.5*\barh}) {5};
        \fi

      \draw[
        draw=black!35,
        line width=0.2pt
      ]
        (0,##1)
        rectangle
        (\barw,##1+\barh);
    }

    \DrawStack{0}#4

    \DrawStack{\barh+\bargap}#3

    \node[
      anchor=east,
      inner sep=0pt,
      outer sep=0pt,
      font=\tiny\bfseries
    ] at
    (-0.08,1.5*\barh+\bargap) {T1};

    \node[
      anchor=east,
      inner sep=0pt,
      outer sep=0pt,
      font=\tiny\bfseries
    ] at
    (-0.08,0.5*\barh) {T2};

  \end{tikzpicture}%
  \endgroup
}

\newcommand{\VerticalTwoBarsS}[4]{%
  \VerticalTwoBars{#1}{#2}{#3}{#4}%
}

\newcommand{\OneLineStackedBar}[5]{%
  \begingroup
  \setlength{\fboxsep}{0pt}%
  \begin{tikzpicture}[
    x=1em,
    y=1em,
    baseline={
      ([yshift=-0.5ex]current bounding box.center)
    }
  ]
    \def\barw{#1}
    \def\barh{0.60}

    \pgfmathsetmacro{\wThree}{#3/#2*\barw}
    \pgfmathsetmacro{\wFour}{#4/#2*\barw}
    \pgfmathsetmacro{\wFive}{#5/#2*\barw}

    \draw[
      fill=g3,
      draw=black!35,
      line width=0.15pt
    ]
      (0,0)
      rectangle
      (\wThree,\barh);

    \draw[
      fill=g4,
      draw=black!35,
      line width=0.15pt
    ]
      (\wThree,0)
      rectangle
      (\wThree+\wFour,\barh);

    \draw[
      fill=g5,
      draw=black!35,
      line width=0.15pt
    ]
      (\wThree+\wFour,0)
      rectangle
      (\barw,\barh);

    \ifdim\wThree pt>0.2pt
      \node[
        font=\tiny\bfseries,
        text=black,
        anchor=center,
        inner sep=0pt
      ] at
      (0.5*\wThree,0.5*\barh) {3};
    \fi

    \ifdim\wFour pt>0.2pt
      \node[
        font=\tiny\bfseries,
        text=black,
        anchor=center,
        inner sep=0pt
      ] at
      (\wThree+0.5*\wFour,0.5*\barh) {4};
    \fi

    \ifdim\wFive pt>0.2pt
      \node[
        font=\tiny\bfseries,
        text=white,
        anchor=center,
        inner sep=0pt
      ] at
      ({0.5*(\wThree+\wFour+\barw)},
 {0.5*\barh}) {5};
    \fi

    \draw[
      draw=black!35,
      line width=0.2pt
    ]
      (0,0)
      rectangle
      (\barw,\barh);

  \end{tikzpicture}%
  \endgroup
}

\newcommand{\ea}{\textit{EduAgent}}

\onlineid{0}

\vgtccategory{Research}

\vgtcinsertpkg

\title{EduAgent: A Visual Feedback Agent for Teaching Python to Novices}

\author{Jinyu Cai\thanks{These authors contributed equally, listed in alphabetical order. e-mail: tokisaka23@gmail.com} %
\and Xinling Du\thanks{These authors contributed equally, listed in alphabetical order. e-mail: xinlingdu77@gmail.com} %
\and Guang Yang\thanks{e-mail: guangyang9811@gmail.com} %
\and Liu Yang\thanks{e-mail: olyangliu@gmail.com} %
\and Lijie Yao\thanks{Corresponding author, e-mail: yaolijie0219@gmail.com}}
\affiliation{
\vspace{-0.8em}
\scriptsize Xi'an Jiaotong-Liverpool University}

\newlength{\TeaserTopH}
\newlength{\TeaserBottomH}
\newsavebox{\TeaserCompositeBox}
\newcommand{\TeaserOverlayLabel}[2]{%
  \node[
    anchor=north east,
    fill=orange!28,
    text=black,
    rounded corners=1.0pt,
    inner xsep=3.5pt,
    inner ysep=1.8pt,
    font=\bfseries\normalsize
  ] at ([xshift=-3pt,yshift=-3pt]#1) {#2};%
}

\newcommand{\TeaserPanelBase}[4]{%
  \begin{tikzpicture}[baseline=(TeaserImage.south)]
    \node[anchor=south west,inner sep=0pt] (TeaserImage) at (0pt,0pt)
      {\includegraphics[height=#1]{#3}};
    #4
  \end{tikzpicture}%
}

\newcommand{\TeaserTopPanel}[3]{%
  \TeaserPanelBase{#1}{#2}{#3}{%
    \draw[black!48,dash pattern=on 1.35pt off 1pt,line width=0.25pt]
      (TeaserImage.south west) -- (TeaserImage.south east);
    \draw[black!48,dash pattern=on 1.35pt off 1pt,line width=0.25pt]
      (TeaserImage.north east) -- (TeaserImage.south east);
    \TeaserOverlayLabel{TeaserImage.north east}{#2}%
  }%
}
\newcommand{\TeaserTopLastPanel}[3]{%
  \TeaserPanelBase{#1}{#2}{#3}{%
    \draw[black!48,dash pattern=on 1.35pt off 1pt,line width=0.25pt]
      (TeaserImage.south west) -- (TeaserImage.south east);
    \TeaserOverlayLabel{TeaserImage.north east}{#2}%
  }%
}
\newcommand{\TeaserBottomPanel}[3]{%
  \TeaserPanelBase{#1}{#2}{#3}{%
    \draw[black!48,dash pattern=on 1.35pt off 1pt,line width=0.25pt]
      (TeaserImage.north east) -- (TeaserImage.south east);
    \TeaserOverlayLabel{TeaserImage.north east}{#2}%
  }%
}

\newcommand{\TeaserSubLabel}[2]{%
  \node[
    anchor=north west,
    fill=orange!28,
    text=black,
    rounded corners=0.4pt,
    inner xsep=0.8pt,
    inner ysep=0.3pt,
    font=\bfseries\scriptsize
  ] at (#1) {#2};%
}

\newcommand{\TeaserPracticePanel}{%
  \TeaserPanelBase{\TeaserBottomH}{f}{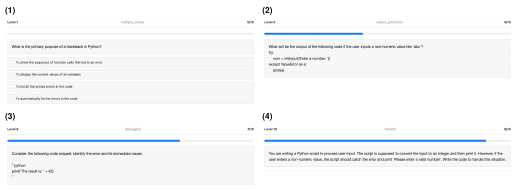}{%
    \TeaserSubLabel{[xshift=2pt,yshift=-3pt]TeaserImage.north west}{f1}
    \TeaserSubLabel{$(TeaserImage.north west)!0.5!(TeaserImage.north east)+(0pt,-3pt)$}{f2}
    \TeaserSubLabel{$(TeaserImage.south west)!0.5!(TeaserImage.north west)+(2pt,-6.5pt)$}{f3}
    \TeaserSubLabel{$(TeaserImage.south west)!0.5!(TeaserImage.north east)+(0pt,-6.5pt)$}{f4}
    \draw[black!48,dash pattern=on 1.35pt off 1pt,line width=0.25pt]
      (TeaserImage.north east) -- (TeaserImage.south east);
    \TeaserOverlayLabel{TeaserImage.north east}{f}%
  }%
}

\newcommand{\TeaserTestPanel}{%
  \TeaserPanelBase{\TeaserBottomH}{g}{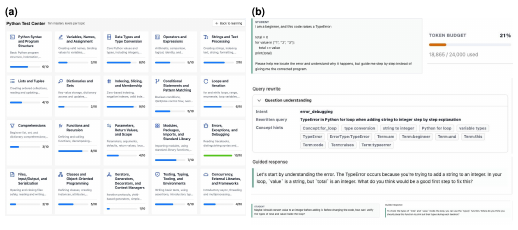}{%
    \TeaserSubLabel{[xshift=2pt,yshift=-1pt]TeaserImage.north west}{g1}
    \TeaserSubLabel{$(TeaserImage.north west)!0.5!(TeaserImage.north east)+(-2pt,-1pt)$}{g2}%
    \draw[black!48,dash pattern=on 1.35pt off 1pt,line width=0.25pt]
      (TeaserImage.north east) -- (TeaserImage.south east);
    \TeaserOverlayLabel{TeaserImage.north east}{g}%
  }%
}

\teaser{
  \centering
  \sbox{\TeaserCompositeBox}{%
    \vbox{\offinterlineskip
      \hbox{%
        \TeaserTopPanel{\TeaserTopH}{a}{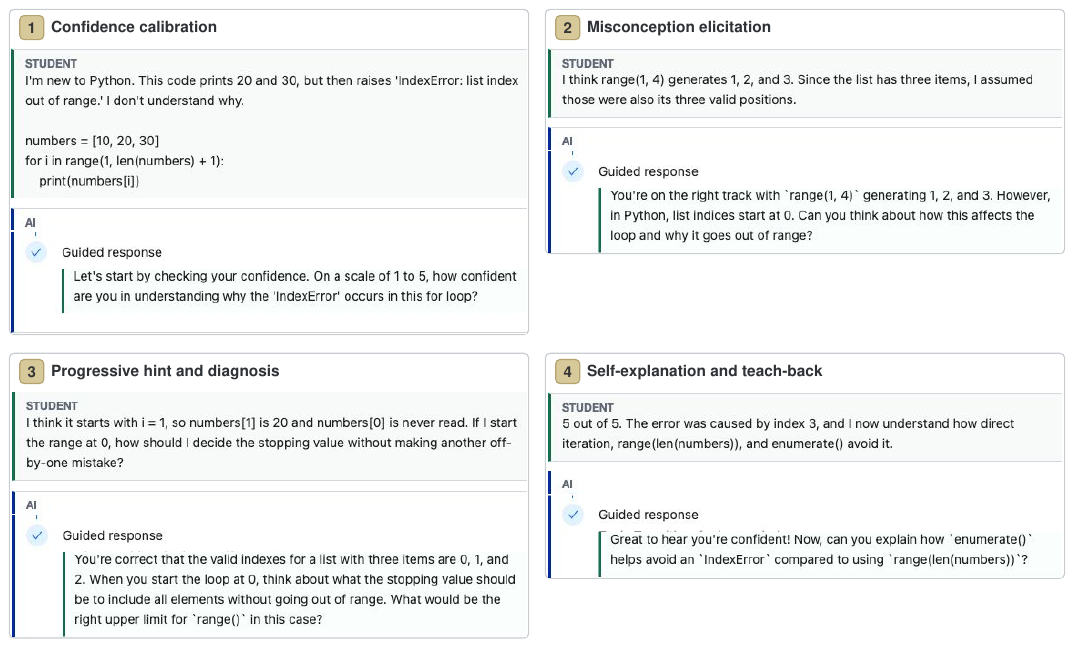}%
        \TeaserTopPanel{\TeaserTopH}{b}{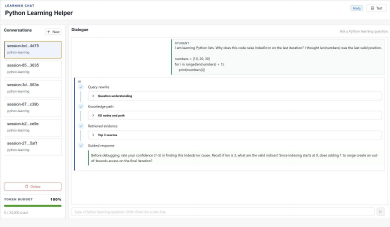}%
        \TeaserTopPanel{\TeaserTopH}{c}{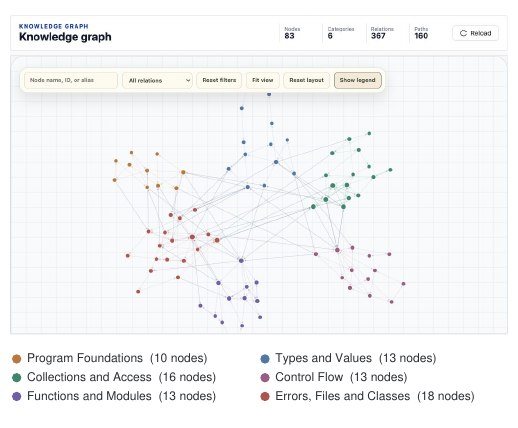}%
        \TeaserTopLastPanel{\TeaserTopH}{d}{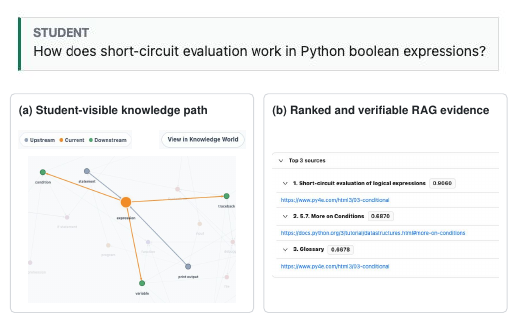}%
      }%
      \hbox{%
        \TeaserBottomPanel{\TeaserBottomH}{e}{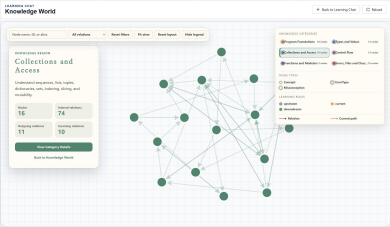}%
        \TeaserPracticePanel%
        \TeaserTestPanel%
      }%
    }%
  }%
  \setlength{\fboxsep}{0pt}%
  \setlength{\fboxrule}{0.35pt}%
  \resizebox{\textwidth}{!}{\fbox{\usebox{\TeaserCompositeBox}}}

  \caption{\textit{EduAgent} integrates guided tutoring, structured knowledge grounding, and verifiable learning evidence for Python learners. Panel (a) shows confidence calibration, misconception elicitation, and guided dialogue. Panel (b) presents the Learning Chat pipeline from a learner question through question understanding, knowledge-path grounding, evidence retrieval, and guided response. Panel (c) displays the global knowledge graph of 83 concepts in six categories. Panel (d) shows a student-visible local knowledge path with ranked, traceable RAG evidence. Panel (e) illustrates the \emph{Collections and Access} knowledge world with category-level explanations and an explorable concept graph. Panel (f) presents four representative question formats: multiple-choice, output-prediction, debugging, and transfer. Panel (g) shows the Test Center integrating guided code debugging, topic-based practice, and visible token-budget feedback.}
  \label{fig:teaser}
}

\abstract{
We implemented \ea, an educational agent that teaches Python to beginners and supports their self-directed learning, and conducted a pilot study to explore learners' interaction experiences and identify improvements needed for the current prototype.
Teaching large-scale programming courses with 700+ students is challenging, as teaching staff cannot answer every question immediately. AI agents can provide scalable, on-demand support, but general-purpose tools may give answers too readily, limiting active reasoning and problem-solving. This motivates educational agents to scale support while preserving learner autonomy and providing pedagogically grounded guidance.
We first conducted a formative study with 40 participants to understand how students use AI for programming and what they expect from an educational agent, identifying needs for guided tutoring, structured knowledge grounding, and visual learning feedback. We then developed \ea, an agent for Python novices to support self-directed learning in teaching activities such as tutorials, and evaluated it in a pilot study with 6 undergraduates. Our ultimate goal is to deploy \ea\ on campus to support large-scale introductory Python teaching.
} 

\keywords{Educational agents, Knowledge graph,  Programming.}

\begin{document}
\raggedbottom
\setlength{\intextsep}{4pt}
\setlength{\abovecaptionskip}{2pt}
\setlength{\belowcaptionskip}{0pt}


\firstsection{Introduction}
\maketitle
Delivering large-scale introductory programming courses is challenging, especially in providing timely support without undermining independent learning. Novices often need immediate help understanding concepts, interpreting errors, and developing debugging strategies. However, in courses with 700+ students, a limited number of professors and teaching assistants are not able to answer every question promptly. Delayed feedback may leave students stuck, while overly direct answers can bypass the reasoning needed for independent problem-solving. Large-scale programming education, therefore, needs on-demand support that guides, rather than replaces, students’ thinking.

An AI agent may be helpful, whereas general-purpose programming agents often prioritize task completion and may provide solutions before students understand the underlying concepts. This differs from our pedagogical goal, in which students need to learn, understand, and ultimately master programming concepts rather than simply complete exercises.
Teaching-oriented agents have therefore explored scaffolding and progressive prompting to encourage reasoning and problem solving~\cite{Xiao:2024:ProgrammingHints, Nathaniel:2025:GenAIScaffoldingProgrammingLogic}. Yet, their pedagogical decisions are often opaque to learners.
Previous work suggests that exposing knowledge paths and retrieved evidence can help learners evaluate AI output, understand conceptual relationships, and stay actively engaged in reasoning~\cite{Chu:2025:LLMAgentsEducation, Ain:2023:EducationalKG, Lewis:2020:RAG, Wang:2024:RAGViz}, motivating visual feedback that makes the concepts and evidence underlying AI guidance inspectable while keeping learners actively involved in reasoning. 
This motivates our research question: How can visual feedback support Python novices in inspecting AI guidance while preserving learner autonomy? 

To fill this gap, we adopt a design process based on students' needs, and develop an educational agent, \ea, for Python beginners. We first conducted a formative study, from which we elicited a set of requirements for our agent. We next implemented \ea, which does not provide direct answers to learners but asks them guided questions, points them to relevant knowledge, and provides corresponding exercises. We then conducted a task-based pilot study with 6 undergraduates to examine interaction experience and improvements, not learning effectiveness.
Our ultimate goal is to support practical large-scale Python teaching for first-year undergraduates with no prior programming experience.

\section{Related Work}

Previous work shows that AI can provide personalized guidance, immediate feedback, adaptive learning, knowledge tracking, code explanation, and multi-level hints~\cite{Sun:2024:ChatGPTProgrammingMode,Chu:2025:LLMAgentsEducation,Chen:2023:GPTutor,Xiao:2024:ProgrammingHints}. However, general-purpose assistants often prioritize task completion over autonomous learning. 
Building on self-directed learning~\cite{Garrison1997} and instructional assistance~\cite{Koedinger2007}, our agent supports conceptual learning through guided dialogue and inspectable evidence.

AI assistants can undermine learning by providing direct or overly complex solutions that encourage students to bypass reasoning and debugging~\cite{Prather:2023:RobotsAreHere}. Students also report concerns about reduced educational value, social interaction, and transferable skills~\cite{Chan:2023:EVTGenAI}. Prior work emphasizes structured guidance, such as strategic hints~\cite{Scarlatos:2025:LLMTutors}, multi-level support~\cite{Xiao:2024:ProgrammingHints}, scaffolding~\cite{Nathaniel:2025:GenAIScaffoldingProgrammingLogic}, and cognitive forcing~\cite{TranLe:2026:CognitiveForcing}. Reliability is equally important. RAG grounds responses in external knowledge~\cite{Lewis:2020:RAG}, knowledge graphs expose conceptual relationships~\cite{Ain:2023:EducationalKG}, verifiable search and RAG visualization make evidence more inspectable~\cite{Liu:2023:VerifiableSearch,Wang:2024:RAGViz}, and structured agents can reduce hallucinations~\cite{Zhao:2025:StructuredAgents}. Building on these directions, we implement a structured AI agent for pedagogically guided and verifiable programming support.

Research in the visualization community explored making the agent's ``black-box'' process visible to users. ChartGPT exposes intermediate output throughout its step-by-step chart-generation process~\cite{Tian:2025:ChartGPT} and Data Formulator enables users to inspect and refine AI-generated results~\cite{Wang:2024:DataFormulator}.  
We integrate knowledge paths and traceable RAG evidence into pedagogical guidance, enabling learners to inspect the agent's grounding during interaction.

\section{Formative Study}
To ground our agent's design in real students' programming learning experiences, we conducted a formative study with students. 
Our study explores three questions: How do students use generative AI for programming? What benefits and risks do they perceive? What support do they expect from a responsible programming agent?
We received ethics approval for our study from our institution’s ethics review board (XJTLU, \textnumero\, ER-LRR-11000180720260527155133).

\subsection{Participants}

\newcommand{\agebar}{%
  \raisebox{-0.05em}{%
    \begin{tikzpicture}[x=0.11cm,y=0.022cm]
      \fill[black!90] (0,0) rectangle (1,24);
      \fill[black!75] (1.08,0) rectangle (2.08,13);
      \fill[black!55] (2.16,0) rectangle (3.16,2);
      \fill[black!40] (3.24,0) rectangle (4.24,1);
    \end{tikzpicture}%
  }%
}

We recruited participants through our institution's student communities and the authors' networks. We had 40 validated participants (24 \male, 13 \female, 2 non-binary, and 1 prefer not to identify their gender; aged 18-34, with the \ProgressBar{38}{40} being between 18 and 24, and \ProgressBar{2}{40} are from 25 to 34.). Most \ProgressBar{39}{40} were STEM majors and undergraduates (\ProgressBar{35}{40}). 
All participants had programming
experience, with Python and Java being the most common among them (\ProgressBar{36}{40}). 
Additionally, nearly all had used general-purpose AI assistants for
programming (\ProgressBar{39}{40}) and programming-specific agents (\ProgressBar{33}{40}), with over half having over one year of experience (\ProgressBar{21}{40}). Most used them frequently—daily (\ProgressBar{17}{40}), or 2–6 times per week(\ProgressBar{16}{40}). 

\subsection{Study Procedure \& Analysis Method}
\noindent\textbf{Study Procedure:}
Participants were first provided with informed consent, and only those who agreed continued and provided demographic information, background information on programming and AI usage. Afterward, participants rated their actual AI-using experience with programming assignments through validated educational 5-point Likert scales \cite{Goh:2025:GAIDependency,Zhang:2026:GAIProgrammingDependency}. Next, participants were also asked to rate and explain their perceived AI usefulness, cost and responsible AI risk, AI acceptance in their programming learning, and how and to what extent AI can help with their programming learning through validated 5-point Likert scales \cite{Sun:2024:ChatGPTProgrammingMode,Chan:2023:EVTGenAI,Ma:2024:ChatGPTProgrammingEducation}. 
Participants were also asked an open-ended question on how AI tools could be improved to assist their programming learning.
The full questionnaire is available in supp.\ materials.  

\vspace{2pt} 
\noindent\textbf{Analysis Method:}
For the quantitative data, such as ratings on Likert scales, we calculated the mean, standard deviation, and score distribution for each Likert item and summarized them by item structure. 
For the qualitative data, i.e., the explanations of their ratings and responses to the open-ended question, we conducted inductive thematic analysis, coding responses descriptively and merging related codes into themes.

\subsection{Results}

\begin{figure}[H]
  \centering

  \begin{subfigure}[t]{\linewidth}
    \centering
    \includegraphics[width=\linewidth]{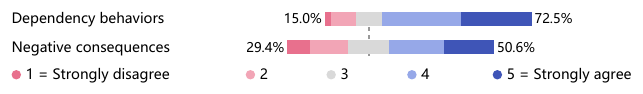}
    \caption{Distribution of AI dependency behaviors in programming}
    \label{fig:formative-b}
  \end{subfigure}

  \vspace{0.4em}

  \begin{subfigure}[t]{\linewidth}
    \centering
    \includegraphics[width=\linewidth]{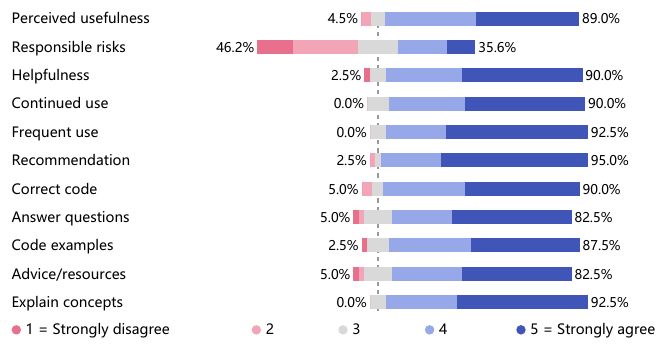}
    \caption{Perceptions and attitudes toward AI tools in programming learning}
    \label{fig:formative-c}
    \end{subfigure}
    
  \caption{Formative-study Likert results.}
  \label{fig:formative-results}
\end{figure}

Regarding the participants actual AI-using experinece wth progamming assignments (\cref{fig:formative-b}), they reported frequent dependency-related behaviors
($M=3.89$, $SD=1.11$) and moderate perceived negative consequences ($M=3.34$, $SD=1.33$), showing that students' overall acceptance of AI programming tools is high, but with the worry of over-reliance. 
Participants reported the perceived AI usefulness in their programming learning is high ($M=4.32$, $SD=0.79$), as well as high perceived cost and responsible AI risks ($M=2.86$, $SD=1.30$) (\cref{fig:formative-c}). Ratings for AI acceptance in participants' programming learning and how and to what extent AI can help with their programming learning are overall positive.

Participants expressed their expectations and requirements in open-ended responses (see Appendix Table~\ref{tab:thematic-analysis}). Participants asked for AI guidance, responsible use, context awareness, verifiable output, and better integration with the programming learning environment. They also expected AI agents to provide guided, trustworthy, and context-aware support that preserves learner agency.
%
These expectations suggest that supporting self-directed learning needs to involve both maintaining learners' engagement in problem solving and enabling them to evaluate the guidance they receive.

\subsection{Design Considerations}

Our findings connect independent problem solving \cite{Garrison1997,Koedinger2007} with inspection of AI guidance, motivating our design of guided tutoring with visible conceptual context and supporting sources.
We thus categorize design requirements into 5 goals (\GoalTag{1} - \GoalTag{5}). In our current work, we implemented \GoalTag{1} - \GoalTag{3} in our \ea\ (see \cref{sec:student-interface}), and discuss the remaining \GoalTag{4}\ \GoalTag{5} in \cref{sec:discussion}.

\vspace{2pt}
\noindent \GoalTag{1}\ \textbf{Learner Autonomy and Guided Tutoring:} 
Students are concerned that AI may weaken independent thinking. Meanwhile, our thematic analysis indicates that students expect guidance, step-by-step tips, opportunities to try before receiving assistance, and Socratic questions. Therefore, the agent should first ask users to try, then gradually upgrade the help to protect learners' autonomy.

\vspace{2pt}
\noindent \GoalTag{2}\ \textbf{Evidence-Grounded Responsible AI Assistance:} 
Participants raised concerns about AI illusion, accuracy and reliability, as well as the need for source verification. This shows that the agent should be able to display evidence retrieval process to help students judge whether the AI's answer is credible.

\vspace{2pt}
\noindent \GoalTag{3}\ \textbf{Interactive Programming Tutoring and Support:} 
Many participants use AI tools for debugging, error localization, examples, notes, exercises, and project level programming. This suggests that the agent should not function as a one-time code generation, but as an interactive coaching workflow.

\vspace{2pt}
\noindent \GoalTag{4}\ \textbf{Personalized Learner Growth and Collaboration:} 
Several codes also show that students are not only concerned about "ask-and-answer" mode of interaction, but also about the impact of AI on the long-term learning process. Therefore, the AI agent should provide students with personalized learning planning and monitor progress. Additionally, multi person collaborative learning scenarios should be supported to ensure peer interaction.

\vspace{2pt}
\noindent \GoalTag{5}\ \textbf{Context-Aware AI Improvement and Integration:} 
Participants also expect the agent to understand the project context, code base status, software version, local running environment, programming terms and course knowledge. Therefore, agent should be context-aware so that it can provide explanations and suggestions consistent with learners' actual projects and environments.

\section{\ea\ Design and Implementation}
Based on the results of our formative study, we designed and implemented our own educational AI agent, which we call \ea, focused on teaching Python to first-year undergraduate students. Below, we first introduce the architecture of \ea, followed by the concrete functions that align with part of our goals.

\subsection{Agent Architecture}

To preserve the students' learning process instead of copy \& paste answers, we designed \ea\ as a constrained AI agent which does not directly forward questions and provide direct answers, but decomposes user inputs into several intermediate steps (\cref{fig:architecture}), including learner context construction, responsible grounding \& teaching decision, and the guided response \& visual feedback:

\begin{figure}[tb]
  \centering
  \includegraphics[width=\columnwidth]{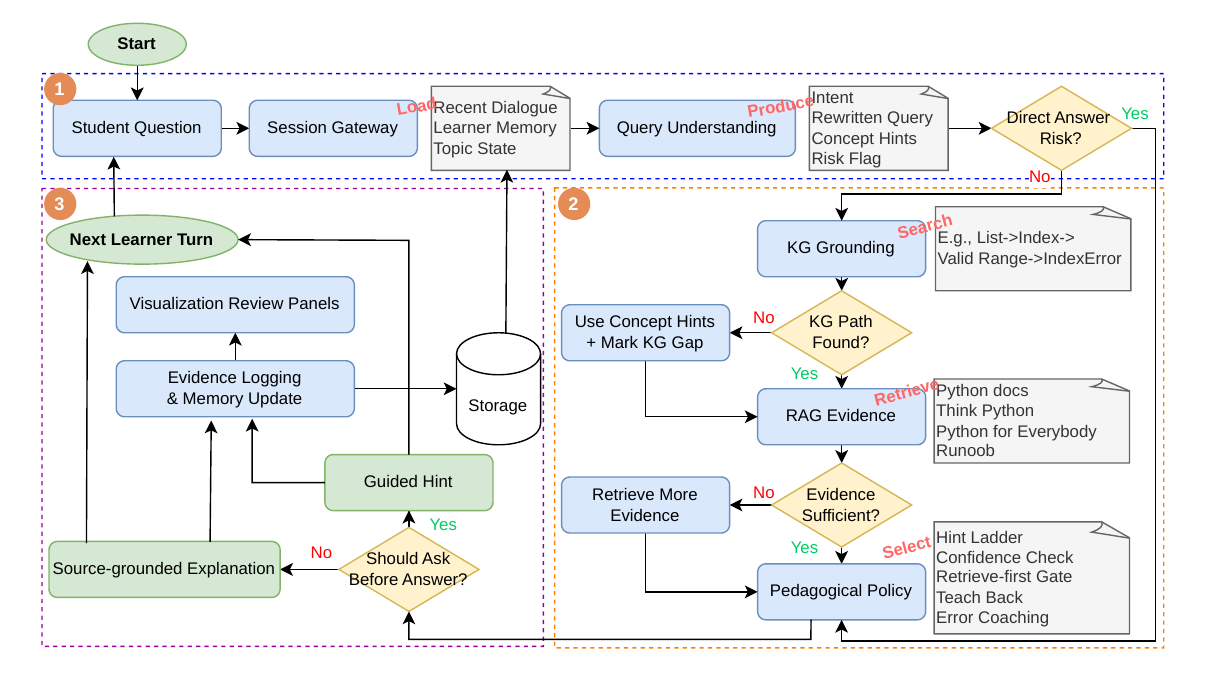}
  \caption{The \ea\ pipeline comprises three stages:
  (1) learner context construction,
  (2) responsible grounding and teaching decision, and
  (3) guided response with a visual feedback.}
  \label{fig:architecture}
  
\end{figure}

\noindent \textbf{Learner Context Construction:}
Learner context is constructed once a student's question is entered. Specifically, the student's question, recent dialogue, learner memory \cite{Zhang:2025:AgentMemorySurvey}, and topic state are packaged so that the AI agent can access previous questions asked by the student, comprehend knowledge gaps, as well as identify current learning topics. Besides, \ea\ enables multi-layer memory storage with memory update operations  (ADD, UPDATE, DELETE, and NONE) \cite{Chhikara:2025:Mem0} and decay-inspired memory scoring based on memory retention \cite{Zhong:2024:MemoryBank}.

\noindent \textbf{Responsible Grounding \& Teaching Decision:}
After question-rewriting in the former stage, our knowledge graph (KG) grounding module \cite{Ain:2023:EducationalKG} then searches related Python-learning knowledge paths describing how knowledge is correlated with upstream foundations and downstream extensions. Retrieval-Augmented Generation (RAG) evidence retrieval \cite{Lewis:2020:RAG} is conducted over four Python learning materials \cite{Zhou:2023:DocPrompting} before pedagogical-policy skills \cite{TranLe:2026:CognitiveForcing,Xiao:2024:ProgrammingHints} are selected and incorporated into the agent workflow based on KG / RAG evidence (\cref{fig:teaser}b).
This stage distinguishes \ea\ by coupling pedagogical guidance with learner-visible knowledge paths and retrieved evidence, rather than exposing these components separately. We introduce it in detail in \cref{sec:student-interface}.

\vspace{2pt}
\noindent \textbf{Guided Response \& Visual Feedback:}
In the last stage, we generated guided responses and wrote the teaching decisions for this turn back to the learning process, which serves the next dialogue turn and visual feedback displaying in the front-end  \cite{Scarlatos:2025:LLMTutors,TranLe:2026:CognitiveForcing}. We recorded relevant information, including dialogue context, central knowledge graph node, knowledge graph path, and confidence score, and advanced the learning progress according to the self-test status across 20 exercise sets (details in \cref{sec:student-interface} \GoalTag{3}), after which we repeated such process.

\subsection{Agent Workspace}
\label{sec:student-interface}

\noindent \GoalTag{1} \textbf{Learner Autonomy and Guided Tutoring:}
In the formative study, we found that participants worried that heavy reliance on AI could weaken their independent thinking ability. 
Therefore, we did not directly give answers by default. Instead, our \ea\ requires learners to attempt answering first. When users were stuck at some stages, our \ea\ gradually provided more assistance according to the hint level. For example, when a Python beginner encountered an IndexError, our agent first asked the learner to identify the specific code and then to separate sections. Finally, a smaller example is produced for attempting. \ea\ does not explain the solution directly, but at a high-level hint. In addition, we used the guardrail to control whether the agent could give complete solutions and implemented teach-back to detect whether the learner fully understood the point rather than simply copying correct answers (\cref{fig:teaser}a).


\noindent \GoalTag{2} \textbf{Evidence-Grounded Responsible AI Assistance:}
Through the questionnaire analysis, we also found that accuracy, reliability, and hallucination were crucial concerns. We thus mapped users' queries into concepts in the knowledge graph before executing semantic retrieval and reranking to acquire related external evidence.

Within the local knowledge graph \cref{fig:teaser}d, we visualized the system using a focus-plus-context approach \cite{Cockburn:2009:FocusContextReview}. We emphasized the current concept node using a bigger orange circle. We represented the upstream concepts in gray and depicted the downstream concepts in green. We retained first-hop neighbors at a comparatively lower opacity as context. We used color encoding to distinguish different node types. Specifically, the current node is orange, while the upstream and downstream concept nodes are represented in gray and green, respectively. We also leveraged the character distribution to help learners identify focal points and avoid distraction from too many visual elements.


The graph provides three interactive levels: Knowledge World, a focused overview, and a detailed network (\cref{fig:teaser}e). It contains 83 beginner-level concepts curated from official Python documentation \cite{python_tutorial}, grouped into 6 clusters (\cref{fig:teaser}c). Candidate relations were automatically extracted from four Python learning resources with source evidence retained; key prerequisite and semantic relations were manually curated. Completeness and relation correctness remain unvalidated by independent experts.
We used the link force to maintain connections representing knowledge relations and the collision force to reduce overlapping situations. Moreover, we used category-aware positional forces to pull nodes into their corresponding regions. For user interaction, we enabled learners to select nodes by search or filter relations by type. We also enabled scaling, translation, and dragging operations on the map. 

Our design showed the invisible grounding procedure as checkable visual feedback \cite{Wang:2024:RAGViz,Liu:2023:VerifiableSearch}. We also enabled learners to directly click on a specific node and ask relevant questions in case they did not know the exact Python terminology.


\vspace{2pt}
\noindent \GoalTag{3} \textbf{Interactive Programming Tutoring and Support:}
We combined interactive programming tutoring with a \textit{Test Center} in \ea. For queries containing code or error messages, we initially recognized intents such as debugging, concept questions, and syntax questions and then asked diagnostic questions to help students locate problems step by step. 
In the \textit{Test Center}, we included 20 sets of exercises on different topics (\cref{fig:teaser}g). We also show learners' current exercise progress through progress bars. Besides, we assigned each participant a direct-answer token budget of 24,000 tokens per 24-hour cycle. We displayed the remaining token budget using a sequential color scale, with one color for each 20-percent interval: green, teal, yellow, orange, and red (from 100\% to 0\%).


We included 10 question types (multiple choice, terminology, syntax, code reading, output prediction, fill-in-the-blank, scenario, debugging, correction, and transfer) in our exercise sets (we depicted 4 representative question types in \cref{fig:teaser}f). We configured the \ea\ to judge answers directly and not provide standard solutions when an answer was incorrect. Through interactive diagnosis, adaptive testing, and visible process feedback, we designed the workspace to help learners program independently.


\section{Pilot Study}
We then conducted a pilot study to examine the current version of \ea\ and to understand what can be improved.

\subsection{Participants}
We recruited 6 participants through the authors' network. All participants were undergraduate students aged 18 to 24 (3 in computer science, 2 in other STEM, and 1 in business). 
Our participants were not familiar with Python (\ProgressBar{4}{6} are self-reported as low, 1 as moderate, and 1 as high). 
Their programming experience was diverse: 3 had less than six months, and the other 3 had more than one year. 
\ProgressBar{4}{6} participants used AI-assisted programming tools and agents before, whereas \ProgressBar{2}{6} had never used.

\subsection{Study Procedure}
Participants were first given informed consent. Those who agreed to the consent form completed a pre-questionnaire, followed by two guided Python programming tasks.
In task 1, participants were asked to examine a list-indexing question, submit a prepared prompt, complete two rounds of self-directed dialogue, and inspect the knowledge path and relevant nodes in Knowledge World. 
Task 2 involved diagnosing an IndexError, following a procedure similar to Task 1. After each task, participants rated \ea\ and the knowledge graph separately and explained their ratings. 
They then completed a 5-point Likert scale and two open-ended questions about how the agent supported their programming learning and what should be improved.
Participants spent approximately 15-18 minutes completing our pilot. 

\subsection{Preliminary Results}
The overall performance ratings for \ea\ were positive {\VerticalTwoBars{4}{7}{{1}{4}{1}}{{0}{4}{2}}}\ \footnote{Full results of ratings on 5-point Likert scales: the value on a bar slice represents the Likert point, and the length of the bar slice shows the number of participants who rated it.} , and so they are for the ratings of knowledge graph {\VerticalTwoBarsS{4}{7}{{0}{2}{4}}{{0}{3}{3}}}\ . 
According to participants' explanations for their ratings, \ProgressBar{5}{6} participants found that our \ea\ explains questions clearly and adaptively (P1–P5). \ProgressBar{6}{6} participants found that the Python knowledge graph implemented in our agent was useful for concept association and knowledge organization.

Regarding our design goals, for \noindent \GoalTag{1} \textbf{Learner Autonomy and Guided Tutoring}, \ProgressBar{5}{6} participants agreed that the agent guided their thinking before giving the answer (\OneLineStackedBar{3}{6}{1}{1}{4});
for \noindent \GoalTag{2} \textbf{Evidence-Grounded Responsible AI Assistance},  all \ProgressBar{6}{6} participants agreed the agent helped assess explanation reliability (\OneLineStackedBar{3}{6}{0}{3}{3});
for \noindent \GoalTag{3} \textbf{Interactive Programming Tutoring and Support}, again all \ProgressBar{6}{6} participants agreed that agents helped understand programming concepts or errors (\OneLineStackedBar{3}{6}{0}{3}{3}). 

For overall evaluation, \ProgressBar{5}{6} rated their interaction experience positively (\OneLineStackedBar{3}{6}{1}{1}{4}) and all \ProgressBar{6}{6} participants said they would use \ea\ in their future learning (\OneLineStackedBar{3}{6}{0}{1}{5}).
Participants reported that \ea\ helped them build a knowledge system of Python (P1, P3, P6) and understand its concepts (P1-P6). P1 highlighted the clear explanations of \ea, its level-appropriate guidance, and knowledge organization. P6 mentions the overall value of the knowledge graph and links to official documentation.

Participants also left us general comments and further expressed their expectations. 
P1 suggested targeted exercises according to the current dialog error points. P3 noted that the agent occasionally failed to interpret the intent behind a follow-up question. P6 recommended adding section labels and visual guides to the knowledge graph. Other feedback involved language switching and the optimization of confidence level questioning methods.

\section{Discussion, Limitations, and Conclusion}
\label{sec:discussion}
Our ultimate goal is to implement a responsible tutoring agent to support the delivery of Python teaching for first-year students. While for our current version of \ea, we did not fully realize the following two goals identified in our formative study:

\noindent \GoalTag{4} \textbf{Personalized Learner Growth and Collaboration:} At the current stage, we did not implement a user account system or permanent server storage. Therefore, we stored memory locally in testers' browsers. Long-term weakness tracking and individual learner profiles are limited. Besides, we did not support collaborative study. Students cannot share their study paths with peers, and teachers cannot observe common mistakes.

\noindent \GoalTag{5} \textbf{Context-Aware AI Improvement and Integration:} Apart from that, we did not integrate a real running environment for Python or related development tools. Specifically, we did not implement a built-in Python interpreter for students to interact with. Meanwhile, we only implemented limited context understanding in the prototype.

Besides, feedback from our pilot participants indicates areas for improvement, including targeted exercises, better follow-up intent recognition, clearer knowledge-graph navigation, consistent language use, and refined confidence questions.

In conclusion, we presented \ea, a preliminary version of an educational agent for teaching delivery support to Python novices. We conducted a formative study to elicit the agent design requirements, implemented \ea\ with visual feedback for the knowledge graph, and conducted a pilot study to examine it. 
Our preliminary results showed that \ea\ could be further upgraded. Future work can be conducted mainly in two aspects. On the one hand, a safe, executable coding environment for focusing on specific code fragments and supporting visual debugging that accurately locates lines of code is required. On the other hand, more visual representations, such as flow charts, could be integrated to help learners memorize the concepts, relationships, and connections of technical stacks.

\clearpage

\section*{Supplemental Materials}
We provide the following supplemental materials to support our work: (a) An appendix of detailed descriptions of questionnaire analysis results. (b) An OSF repository where we uploaded all the related materials for the formative study, \ea\ system, and the pilot study. Our OSF repository is at \url{https://doi.org/10.17605/OSF.IO/FUVKD}.

\section*{Acknowledgments}
We acknowledge all participants. We used a large language model (ChatGPT) to help polish language and improve clarity during the writing process.
This work is partially funded by the XJTLU TDF, grant \textnumero\ TDF2425-R30-283 and \textnumero\ TDFEASE-R1-2526-42.

\bibliographystyle{abbrv-doi}

\bibliography{template}

\clearpage
\appendix
\onecolumn
\section*{Appendix}
\section{Qualitative Analysis Details}
\label{app:qualitative-analysis}

\small
\setlength{\LTleft}{0pt}
\setlength{\LTright}{\fill}

\begin{longtable}{p{0.22\linewidth} p{0.22\linewidth} p{0.40\linewidth} p{0.08\linewidth}}
\caption{Themes, Representative Codes, Quotes, and Participants}
\label{tab:thematic-analysis}\\
\toprule
\textbf{Theme} & \textbf{Sub-theme / Coding} & \textbf{Representative Quotes} & \textbf{Participants} \\
\midrule
\endfirsthead

\caption[]{Themes, Representative Codes, Quotes, and Participants (continued)}\\
\toprule
\textbf{Theme} & \textbf{Sub-theme / Coding} & \textbf{Representative Quotes} & \textbf{Participants} \\
\midrule
\endhead

\multirow{2}{=}{AI as a Practical Learning and Programming Support Tool}
& Speeds up task completion
& ``AI can help me save a lot of time and improve efficiency, such as quickly generating code, so that I can focus on other important things.''
& P28 \\

& Debugs errors
& ``Before, I had to search error messages one by one, and one error could take half an hour. Now I can give the problem to an agent, and it can debug and correct errors by itself.''
& P13 \\

\midrule
\multirow{2}{=}{AI as a Personalized Conceptual Learning Companion}
& Explains programming concepts
& ``AI explains programming concepts in a more understandable way, and the examples make them more concrete.''
& P15 \\

& Simplifies complex knowledge
& ``It can transform complex textbook knowledge into simple language.''
& P12 \\

\midrule
\multirow{2}{=}{Concerns about Dependency and Skill Development}
& Dependency seems unavoidable
& ``AI is so powerful that it may tempt me to keep using it.''
& P6 \\

& Skill stagnation or ability decline
& ``Over-reliance on AI will weaken my independent thinking ability.''
& P24 \\

\midrule
\multirow{2}{=}{Responsible and Strategic Use of AI}
& Guide instead of giving answers
& ``AI should not directly complete the whole project for me, but should provide problem-solving clues so that I can still practice debugging and optimizing code independently.''
& P40 \\

& Human motivation matters
& ``It can help, but you need self-discipline.''
& P40 \\

\midrule
\multirow{2}{=}{Trust, Accuracy, and Verification Concerns}
& Accuracy or reliability concern
& ``Current AI tools are not perfect and may make mistakes, so they can still be insufficient when answering programming questions or explaining concepts.''
& P4 \\

& Hallucination concern
& ``AI has obvious hallucination problems. In real scenarios, human verification and intervention are still necessary.''
& P16 \\

\midrule
\multirow{2}{=}{Guided and Responsible Learning Support}
& Guide instead of giving answers
& ``It should guide users to think rather than directly give the answer.''
& P28 \\

& Limit direct answer generation
& ``Provide ideas instead of directly giving answers.''
& P31 \\

\midrule
\multirow{2}{=}{Personalized and Context-aware Programming Support}
& Project or codebase context awareness
& ``I hope it can better understand the whole project architecture. If it could directly read the codebase or complex backend database design to troubleshoot problems, that would be ideal.''
& P37 \\

& Version or environment awareness
& ``Some AI-generated code reports errors because of software version issues. I hope AI can recognize the software version or programming environment and provide suitable code.''
& P9 \\

\midrule
\multirow{2}{=}{Conceptual Explanation and Practice Support}
& Add comments and explanations
& ``It should add more trustworthy comments and solutions for local projects.''
& P22 \\

& Generate exercises or quizzes
& ``After each main section, it could provide a short review quiz or structured summary.''
& P16 \\

\midrule
\multirow{2}{=}{Trustworthy and Verifiable AI Assistance}
& Hallucination reduction
& ``Reduce hallucinations.''
& P12 \\

& Source citation or verification
& ``The tool should clearly mark uncertain content that needs manual verification.''
& P24 \\

\midrule
\multirow{2}{=}{Usability, Access, and Integration Improvement}
& Better intent understanding
& ``AI should better understand users' needs and avoid misunderstanding the core meaning of a question.''
& P30 \\

& Token cost or quota improvement
& ``Lower the token cost.''
& P21 \\

\bottomrule
\end{longtable}

\clearpage
\end{document}